\pdfoutput=1
\documentclass[conference]{IEEEtran}
\IEEEoverridecommandlockouts

\usepackage{cite}
\usepackage{amsmath,amssymb,amsfonts}
\usepackage{graphicx}
\usepackage{textcomp}
\usepackage{xcolor}
\usepackage{booktabs}
\usepackage{multirow}
\usepackage{tabularx}
\usepackage{enumitem}
\usepackage{siunitx}
\usepackage{xspace}
\usepackage[T1]{fontenc}
\usepackage{url}
\usepackage{balance}
\usepackage[a4paper,total={184mm,239mm}]{geometry}

\graphicspath{{figures/}}
\newcommand{\para}[1]{\vspace{0.5em}\noindent\textbf{#1}}
\newcommand{\llamacpp}{\texttt{llama.cpp}\xspace}

\begin{document}

\renewcommand{\paragraph}[1]{{\vspace{0.5em}\noindent\textbf{#1}}}

\title{Optimizing LLM Inference on Heterogeneous \\Edge SoCs with Operator-Level Controls}

\author{
\IEEEauthorblockN{
    Hanzhang Ma\IEEEauthorrefmark{1}\IEEEauthorrefmark{3}\IEEEauthorrefmark{4},
    Qianjun Zheng\IEEEauthorrefmark{2}\IEEEauthorrefmark{3}\IEEEauthorrefmark{4},
    Bohua Zou\IEEEauthorrefmark{2}\IEEEauthorrefmark{3},
    Debayan Roy\IEEEauthorrefmark{3},\\
    Sudeep Kanav\IEEEauthorrefmark{3},
    Binqi Sun\IEEEauthorrefmark{2},
    Lin Wang\IEEEauthorrefmark{1},
    Yutao Liu\IEEEauthorrefmark{3}
    \thanks{\IEEEauthorrefmark{4}Equal contribution.}
    \thanks{Accepted at the Design, Automation and Test in Europe Conference (DATE) 2027. This is the author's version of the work.}
}
\IEEEauthorblockA{
    \IEEEauthorrefmark{1}\textit{Paderborn University}, Germany \\
    \IEEEauthorrefmark{2}\textit{Technical University of Munich}, Germany \\
    \IEEEauthorrefmark{3}\textit{Huawei Hilbert Research Center (Dresden)}, Germany
}
\IEEEauthorblockA{
    \{hanzhang.ma3, qianjun.zheng, bohua.zou, debayan.roy6, sudeep.kanav, liuyutao2\}@huawei.com,\\
    binqi.sun@tum.de, lin.wang@uni-paderborn.de
}
\vspace{-0.5cm}
}

\maketitle

\begin{abstract}
On-device large language model (LLM) inference on heterogeneous edge systems-on-chip (SoCs) can improve privacy, latency, and energy efficiency.
However, efficiently exploiting CPU--NPU heterogeneity is challenging because matrix multiplication (MM) performance varies substantially across tensor geometries and accelerator configurations, while NPU execution may also face limited accelerator-addressable memory.
We present a two-stage framework for shape-aware MM placement in edge LLM inference.
Stage~1 profiles each unique MM geometry across CPU and NPU configurations, while Stage~2 selects MM instances for NPU execution under the memory budget, accounting for activation buffers shared by equal-geometry MMs.
We realize this framework in a 3,000-LOC Rockchip NPU backend for \texttt{llama.cpp} supporting fine-grained placement, multi-core NPU execution, and efficient memory and layout management.
Across 18 model--quantization pairs, shape-aware placement improves average prefill/decode throughput by 32.9\%/20.2\% over the shape-unaware first-come, first-served  (FCFS) strategy and 253.8\%/12.6\% over the CPU-only strategy, outperforming both in every pair.

\end{abstract}


\section{Introduction}
On-device large language model (LLM) inference is gaining attention for improved privacy, reduced cloud dependence, and stable latency in interactive applications.
Meeting these on-device performance demands under tight energy and thermal budgets increasingly requires exploiting the heterogeneous CPUs, GPUs, and neural processing units (NPUs) integrated in edge systems-on-chip (SoCs).

Existing LLM inference engines expose limited deployment controls.
Operator-level offloading typically depends on operator support or simple tensor-dimension thresholds; otherwise, engines expose only a layer count, as in \texttt{llama.cpp}~\cite{llamacpp}, which offloads layers based on accelerator memory capacity.
Prior systems make different assumptions: \texttt{llm.npu}~\cite{xu2025llmnpu} favors NPU execution during prefill, PowerInfer-2~\cite{xue2024powerinfer2} targets activation-sparse models only, and HeteroInfer~\cite{chen2025heteroinfer} exploits higher aggregate memory bandwidth from concurrent GPU--NPU execution via tensor partitioning.
However, they do not jointly consider operator shape, backend choice, accelerator configuration, and, where applicable, limits on accelerator-addressable shared memory.
Thus, the best deployment depends on model architecture, workload shape, and the performance characteristics and system constraints of the target platform.

\begin{table}[b]
    \caption{Execution‑time share of all MM operators in a forward pass of the Llama3.2‑1B model running on the CPU.}
    \vspace{-2mm}
    \label{tab:breakdown}
    \centering
    \resizebox{0.9\columnwidth}{!}{
    \begin{tabular}{c|cccc|c}
    \toprule
         &  QKV Proj. & Attn.+Out Proj. & FFN & LM head & Total\\
    \midrule
         Prefill & 9.02\% & 7.31\% & 73.72\% & 8.39\% & \textbf{98.44\%} \\
         Decode & 8.18\% & 6.46\% & 63.23\% & 19.76\% & \textbf{97.63\%} \\
    \bottomrule
    \end{tabular}
    }
\end{table}

In transformer-based LLMs, \emph{matrix multiplication (MM) dominates this deployment problem}, underpinning attention, feed-forward networks (FFNs), and the language-modeling (LM) head.
Prefill is dominated by matrix-matrix multiplication, while decode primarily uses matrix-vector multiplication~\cite{alizadeh2024llm}.
Consistent with prior profiling by \texttt{ProfInfer}~\cite{zou2026profinfer}, our measurements show that MMs account for over 97\% of runtime in both phases, see Table~\ref{tab:breakdown}.
Thus, heterogeneous deployment largely reduces to \emph{which MMs to offload and how to configure them}.

\begin{figure}
    \centering
    \includegraphics[width=0.95\columnwidth]{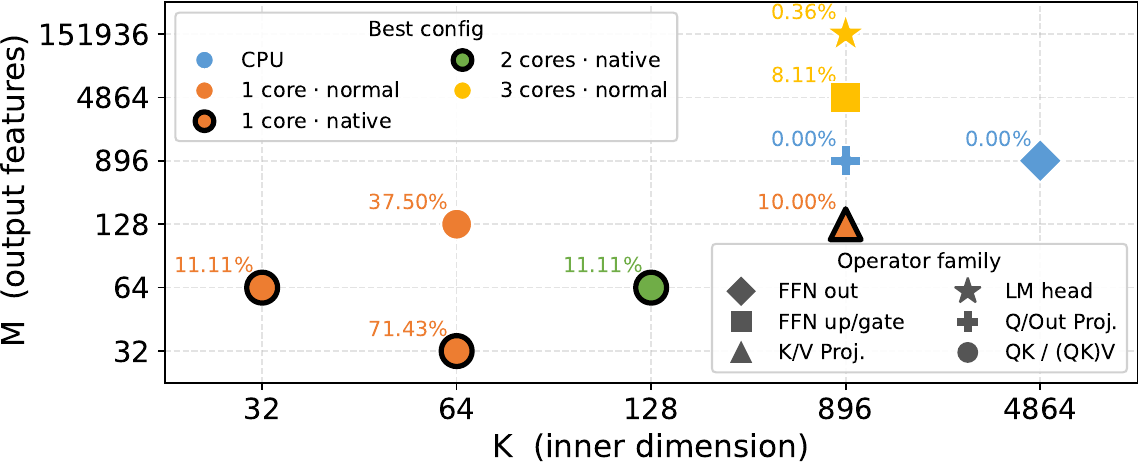}
    \vspace{-2mm}
    \caption{Optimal feasible configurations in the decode phase ($N=1$) of Qwen2.5-0.5B F16. Labels give the operator family, core count, activation layout, and throughput improvement over the CPU backend.}
    \label{fig:moti-op-config}
\end{figure}

This optimization is challenging for four reasons.
\textit{First}, accelerator performance is shape- and configuration-dependent: an MM may favor the CPU for one geometry and the NPU for another, while the best NPU core count and activation layout also vary; see Figure~\ref{fig:moti-op-config}.
\textit{Second}, prefill and decode present different activation shapes to the same weights, so a single deployment plan need not be optimal for both.
\textit{Third}, some edge NPUs have limited accelerator-addressable memory~\cite{farshchi2019integrating,negrut2014unified}; on the evaluated Rockchip platform, the NPU has a 4~GiB device-visible address space~\cite{rknn_sdk_guide,rk_iommu_driver}.
Moreover, equal-geometry MMs can share activation buffers, making selection costs non-additive.
\textit{Finally}, no simple model maps MM geometry and configuration to runtime, making exhaustive exploration impractical.

\para{Our approach.}
We propose a \emph{two-stage, shape-aware placement framework} that combines empirical profiling with memory-aware optimization, so that offloading decisions follow measured backend behavior rather than coarse heuristics.
In \textit{Stage~1}, we exploit repeated transformer structure to \emph{group MMs by geometry} and profile CPU and NPU execution across available configurations, selecting the fastest NPU configuration for each geometry.
In \textit{Stage~2}, we use the measured time savings to select MM instances for NPU execution \emph{to maximize cumulative time savings} under its memory budget, charging shared activation buffers once per geometry.
We formulate this problem as an \emph{integer linear program} (ILP) and develop a \emph{knapsack-based dynamic program} that achieves nearly identical placements at much lower optimization overhead.
We optimize prefill and decode separately because their activation dimensions and memory costs differ.

To realize this framework, we develop a \emph{3,000-LOC Rockchip NPU backend}
in \llamacpp\footnote{Available at \url{https://anonymous.4open.science/r/llamacppAEE3/}.}.
Built on RKNN Toolkit2~\cite{rknn_sdk_guide}, it supports 8-bit and half-precision NPU MM execution, memory/layout management for \emph{selective operator offloading}, \emph{parallel} layout transformation, and \emph{multi-core} NPU MM execution.
Our extended \llamacpp exposes \emph{three per-MM deployment dimensions}---backend, NPU-core assignment, and activation layout---enabling shape-aware placement.
The method is model-agnostic and can be \emph{ported} to other CPU--accelerator pairs with comparable per-operator controls, with Stage~2 adapted to platform-specific resource constraints.

\para{Contributions.}
This paper makes the following contributions:
\begin{enumerate}[leftmargin=1.5em, itemsep=0.2em, topsep=0.2em]
    \item To our knowledge, we present the first shape-aware MM placement framework for heterogeneous CPU--NPU LLM inference that combines measured per-geometry performance with memory-constrained optimization, including shared activation costs. We formulate the placement as an ILP and develop an efficient knapsack-based alternative.

    \item We develop a configurable 3,000-LOC Rockchip NPU backend for \llamacpp exposing per-MM control over backend, NPU-core assignment, and activation layout, together with multi-core MM execution and efficient memory and layout management.

    \item Across 18 model--quantization pairs on an Orange Pi 5 Pro, shape-aware placement improves prefill and decode throughput over shape-unaware FCFS by 32.9\% and 20.2\% on average and is faster in every pair. Compared with CPU-only inference, it improves throughput by 253.8\% and 12.6\%, while reducing board-level decode power by 29\% and energy per token by 38\%.
\end{enumerate}

\section{Background}
\label{sec:background}

\para{NPU architectures in edge SoCs.}
Modern mobile and embedded SoCs integrate CPUs, GPUs, and NPUs~\cite{snapdragon,dimensity}.
NPUs exploit systolic arrays or similar tensor architectures for high-throughput, energy-efficient matrix multiplication (MM)~\cite{liu2020systolic,jouppi2017datacenter}.
Edge NPUs typically share system DRAM~\cite{codrescu2014hexagon}, but their device-visible address spaces may be smaller than the available DRAM capacity.
Many edge NPUs are multi-core and are accessed through vendor APIs that expose tensor operators with limited execution controls~\cite{zhouyi_npu_architecture,rknn_sdk_guide}.
These APIs may support multiple tensor layouts while hiding internal tiling and scheduling, making performance difficult to predict across matrix geometries and configurations.
For example, the RK3588s SoC on the Orange Pi 5 Pro board integrates a three-core NPU.
RKNN exposes core-selection and tensor-layout controls, with a 4~GiB device-visible address space per IOMMU domain~\cite{rknn_sdk_guide,rk_iommu_driver}.
Together, these constraints motivate empirical profiling and memory-aware, geometry-sensitive NPU placement.

\para{LLM inference engines.}
Lightweight C/C++ engines such as \llamacpp~\cite{llamacpp}, MLC-LLM~\cite{mlc-llm}, MNN-LLM~\cite{wang2024mnn}, and ONNX Runtime GenAI~\cite{onnxruntime_genai} support efficient on-device LLM inference.
However, NPU support remains vendor-dependent, requiring dedicated backend integration to exploit accelerator capabilities and expose execution controls.
We build on \llamacpp because its GGML tensor framework supports heterogeneous execution and provides flexible interfaces for integrating new accelerator backends.

\section{Optimizing Operator-Level Controls}\label{sec:methods}
We focus on the matrix multiplications (MMs) that dominate LLM inference.
We describe an MM by its geometry $G=(M,K,N)$, where an $M\times K$ weight matrix is multiplied by a $K\times N$ activation matrix.
Our method has two stages: Stage~1 profiles each unique geometry on the CPU and across supported NPU configurations, while Stage~2 uses the measured performance benefits to select MM instances for NPU execution under its memory budget.
We optimize either prefill or decode according to the target use case, since their activation shapes differ: $N$ depends on the prompt length in prefill and equals one in decode.
Co-optimizing prefill and decode under a shared memory budget, or sequentially optimizing one phase while freezing the other, is left for future work.

\subsection{Stage 1: Profile each MM geometry}\label{sec:stage1}
An MM can execute on the CPU or on the NPU using one of the supported configurations in $\mathcal{C}$, which may differ in factors such as core count and activation layout.
Transformer blocks repeat the same MM geometries across layers.
We exploit this regularity by profiling each unique geometry once and reusing its measurements for all matching MM instances, reducing configuration exploration over all MMs to a small set of independent geometry-level microbenchmarks.
For each geometry, we build the compute graph once and measure warmed-up execution time, excluding graph construction, allocation, weight-layout conversion, and unrelated engine work.

For phase $p\in\{\text{prefill},\text{decode}\}$, we retain the fastest supported NPU configuration:
\begin{equation}
t_p^{\mathrm{NPU}}(G)
=
\min_{c\in\mathcal{C}} t_p(G,c),
\end{equation}
and define its time saving over CPU execution as
\begin{equation}
\Delta t_p(G)
=
t_p^{\mathrm{CPU}}(G)-t_p^{\mathrm{NPU}}(G).
\end{equation}
A positive $\Delta t_p(G)$ indicates that NPU execution is beneficial; otherwise, the geometry remains on the CPU. The selected NPU configuration and its memory cost are passed to Stage~2. Stage~2 sums these savings over MM instances.
We \emph{omit CPU--NPU transition costs} because they depend on the overall offloading pattern rather than adding independently per MM: an MM that is unprofitable in isolation may become beneficial when other MMs are also offloaded.
A fixed transition penalty degraded the resulting offloading decisions in our experiments.

\subsection{Stage 2: Select MMs under the memory budget}\label{sec:stage2}
Stage~2 selects a set $S$ of MM instances for NPU execution using the per-instance time savings measured in Stage~1:
\begin{equation}\label{eq:objective}
\max_S \sum_{i\in S}\Delta t_p(G_i)
\qquad\text{subject to}\qquad
M(S)\leq B,
\end{equation}
where $G_i$ is the geometry of MM instance $i$, $M(S)$ is the NPU memory required by the selected set, and $B$ is the NPU-addressable memory budget.
Under our additive latency model, maximizing total time saving is equivalent to minimizing predicted forward-pass latency.
Selected MMs use their best Stage~1 NPU configuration; all others remain on the CPU, and selecting no MMs is equivalent to the CPU-only baseline.

\para{Why $M(S)$ is not additive.}
Let $G_1,G_2,\dots,G_\kappa$ denote the candidate geometries with $\Delta t_p(G_g)>0$, and let $n_g$ be the number of MM instances of geometry $G_g$.
Each selected MM instance requires $w_g$ bytes of resident weights, whereas its $a_g$-byte activation buffer is shared by all selected instances of the same geometry; $a_g$ also includes any input replication required by the selected NPU configuration, e.g., for multi-core execution.
We fix the fastest Stage~1 configuration during Stage~2 NPU placement because configuration-dependent activation memory is small relative to resident weight memory in our setting; joint configuration--placement optimization is left for future work.
With $x_g\in\{0,1,\dots,n_g\}$ selected instances per geometry,
\begin{equation}\label{eq:mem}
M(S)=\sum_{g=1}^{\kappa}\bigl(x_g\,w_g + [x_g>0]\,a_g\bigr).
\end{equation}
The indicator introduces a \emph{fixed charge} per selected geometry: the first selected instance incurs both weight and activation costs, while each additional instance incurs only its weight cost.
Charging $a_g$ per instance overestimates memory and wastes NPU capacity, whereas omitting it underestimates memory and may produce infeasible plans, potentially causing allocation failures or \emph{segmentation faults}.
Equation~\eqref{eq:mem} avoids both and makes geometry grouping relevant to memory-aware placement, just as it is for profiling.

\subsubsection{Integer Linear Programming (ILP)}\label{sec:ilp}
For each candidate geometry $G_g$, let $x_g\in\{0,\dots,n_g\}$ denote the number of selected instances and $y_g\in\{0,1\}$ indicate whether any instance is selected.
The ILP maximizes $\sum_g x_g\Delta t_p(G_g)$ subject to $\sum_g(x_gw_g+y_ga_g)\le B$ and $y_g\le x_g\le n_gy_g$ for all $g$.
Geometry-level aggregation requires only $2\kappa$ variables.
When $0<x_g<n_g$, we realize the selected counts by traversing transformer layers in order, thereby prioritizing co-offloading MMs within the same layer and potentially reducing CPU--NPU transitions.

\subsubsection{Knapsack-based approach}\label{sec:knapsack}
To avoid an external ILP solver, we use a dynamic-programming approximation that conservatively removes the fixed charge.
First, we reserve $a_g$ for every candidate geometry, which fits within $B$ for all evaluated LLMs, leaving only the weight costs to optimize.
Second, we binary-decompose the $n_g$ repeated MMs into $O(\log n_g)$ bundles, including a residual bundle so that any count in $[0,n_g]$ is representable.
Each bundle's value is its total time saving and its cost is its weight memory.
We then solve a standard 0/1 knapsack over the resulting $|\mathcal{I}|=\sum_g O(\log n_g)$ items.
Memory costs and the remaining budget are expressed exactly in fixed-size units, yielding a DP capacity $\hat{B}$ and $O(|\mathcal{I}|\hat{B})$ complexity.
Backtracking recovers the selected counts.
The approximation may waste the activation memory reserved for geometries that remain unselected; Section~\ref{sec:solver-runtime} shows negligible throughput loss in our evaluation.

\section{Exposing Operator-Level Controls}\label{sec:implementation}
This section describes our roughly 3,000-LOC \llamacpp backend for the Rockchip NPU on the Orange Pi 5 Pro.
It enables MM offloading and exposes the per-operator controls required by Section~\ref{sec:methods}: backend selection, NPU-core count, and activation layout.
The backend builds on the RKNN C runtime APIs of RKNN Toolkit2~\cite{rknn_sdk_guide}.

\subsection{Rockchip NPU backend integration}
A GGML backend provides three main interfaces: a \emph{registry}, a \emph{device}, and an \emph{execution} interface.
For RKNPU, these register the backend and its thread capacity, load the Stage~2 placement plan at initialization, and invoke the NPU operator implementations, respectively.
We declare RKNPU as \texttt{GGML\_BACKEND\_DEVICE\_TYPE\_ACCEL} rather than \texttt{\_TYPE\_GPU}, because the latter disables the aarch64 NEON weight-repacking paths and degrades CPU-side MM throughput by 2--3$\times$ for operators left on the CPU.

We instrument \texttt{supports\_op}, which GGML uses to partition the compute graph, to enable operator-level placement.
During warm-up, it consults the placement plan for each MM and caches the resulting decision together with its core mask and activation layout in phase-specific hash sets, allowing constant-time dispatch thereafter.

Our microbenchmarks reveal an RKNN MM limitation on the evaluated RK3588s stack: for $K>8192$, the API may return successfully while producing incorrect results, so such MMs are rejected.
Each candidate geometry is validated through a short end-to-end run that confirms NPU execution and filters crashes, timeouts, and silent CPU fallback.

\subsection{Multi-core NPU matrix multiplication}
On the evaluated RKNN stack, \texttt{rknn\_matmul\_run} executes a single MM on only one NPU core; configuring a multi-core mask does not distribute one invocation across multiple cores.
To exploit all three NPU cores, we partition the $M_i\times K_i$ weight matrix along $M$ into up to three roughly equal row slices, with dedicated CPU threads dispatching the slices to different NPU cores.
Because the slices produce disjoint output rows, no reduction is required.
For each offloaded MM, the deployment plan specifies the core count selected during profiling; for small geometries, multi-core dispatch overhead can outweigh the additional parallelism.

\para{GGML Q8\_0 support.}
Q8\_0 stores each block of 32 signed 8-bit weights with a shared FP16 scale $d_g$, while the corresponding GGML execution path uses FP32 activations and outputs.
RKNN does not reliably support this block-wise quantization with FP32 outputs, so we use a four-stage pipeline:
(1)~dequantize each weight block using $d_g$ and requantize it to INT8 with a per-row scale $s_B$;
(2)~quantize FP32 activations to INT8 with scale $s_A$;
(3)~compute $C_{\mathrm{int32}}=A_{\mathrm{int8}}B_{\mathrm{int8}}$ on the NPU; and
(4)~rescale the output to FP32 using $s_A s_B$.
Weight conversion is performed once during warm-up and reused thereafter; activation quantization and output rescaling remain online.

\subsection{Matrix layout configuration}
\llamacpp stores tensors row-major, whereas RKNN requires backend-specific layouts.\footnote{Details in the Rockchip RKNN SDK User Manual~\cite{rknn_sdk_guide}.}
For best performance, weights use RKNN's \emph{native} 4D tiled layout $(\lceil M_i/s_M\rceil,\lceil K_i/s_K\rceil,s_M,s_K)$, with
$(s_M,s_K)=(16,32)$ for FP16 and $(32,32)$ for INT8.
Activations use either \emph{normal} (row-major) or \emph{performance} layout; the latter uses the 3D shape
$(\lceil K_i/s_K\rceil,N,s_K)$ with $s_K=8$ for FP16 and $16$ for INT8.
Their relative performance depends on MM geometry, so profiling selects the activation layout and warm-up caches it for each offloaded MM. RKNN's layout-conversion utility is single-threaded; we parallelize conversion across CPU threads over disjoint output rows, improving conversion speed by up to $4\times$ and reducing warm-up time.

\subsection{Memory management}
Two buffer abstractions amortize allocation across forward passes.
A \emph{weight buffer} stores the pre-transformed weight slice for each NPU core, indexed by operator and core mask, and is allocated once during warm-up and reused thereafter; for the $(128256,2048,1)$ LM head, avoiding repeated weight transfers saves up to 1.5~s per call.
An \emph{activation buffer} stores intermediate tensors for a given $(M_i,K_i,N_i)$ and core mask and is shared across MM instances of the same geometry under the selected configuration---the sharing modeled by Equation~\eqref{eq:mem}.

\para{Enforcing the address-space constraint.}
The evaluated RKNPU stack provides a 4~GiB device-visible address space (Section~\ref{sec:background}), so every NPU allocation counts against this budget.
We maintain an atomic counter of allocated bytes as a runtime safeguard.
During warm-up, \texttt{supports\_op} assigns an MM to the CPU if its allocation would exceed the configured budget, even when the deployment plan requests NPU execution.

\begin{table*}[t]
\caption{Prefill and decode throughput (tokens/s) on Orange Pi 5 Pro: mean (sd) of 10 runs; bold marks the best strategy per phase.}
\label{tab:p0-throughput}
\centering
\setlength{\tabcolsep}{2.6pt}
\scriptsize
\renewcommand{\arraystretch}{0.92}
\begin{tabular}{llrrrrrrrrrr}
\toprule
& & \multicolumn{5}{c}{Prefill} & \multicolumn{5}{c}{Decode} \\
\cmidrule(lr){3-7}\cmidrule(lr){8-12}
Model & Quant. & CPU & FCFS & \shortstack[r]{HeteroInfer} & Knapsack & ILP & CPU & FCFS & \shortstack[r]{HeteroInfer} & Knapsack & ILP \\
\midrule
G-1B & F16 & 80.53\,{\tiny(0.92)} & 167.80\,{\tiny(1.32)} & 180.28\,{\tiny(1.43)} & \textbf{215.47\,{\tiny(0.59)}} & \textbf{215.47\,{\tiny(0.59)}} & 11.00\,{\tiny(0.02)} & 11.21\,{\tiny(0.06)} & 12.36\,{\tiny(0.13)} & \textbf{12.70\,{\tiny(0.14)}} & \textbf{12.70\,{\tiny(0.14)}} \\
 & Q8 & 72.30\,{\tiny(0.03)} & 219.40\,{\tiny(2.69)} & 230.55\,{\tiny(1.77)} & \textbf{300.36\,{\tiny(1.63)}} & \textbf{300.36\,{\tiny(1.63)}} & 19.14\,{\tiny(0.03)} & 16.13\,{\tiny(0.16)} & 20.45\,{\tiny(0.72)} & \textbf{21.16\,{\tiny(0.12)}} & \textbf{21.16\,{\tiny(0.12)}} \\
G-4B & F16 & 18.61\,{\tiny(0.02)} & 32.22\,{\tiny(0.62)} & 29.49\,{\tiny(0.17)} & \textbf{37.66\,{\tiny(0.11)}} & \textbf{37.66\,{\tiny(0.11)}} & 2.89\,{\tiny(0.01)} & 2.96\,{\tiny(0.02)} & 3.22\,{\tiny(0.03)} & \textbf{3.26\,{\tiny(0.02)}} & \textbf{3.26\,{\tiny(0.02)}} \\
 & Q8 & 16.35\,{\tiny(0.01)} & 40.97\,{\tiny(0.12)} & 40.69\,{\tiny(0.09)} & \textbf{43.56\,{\tiny(0.30)}} & \textbf{43.56\,{\tiny(0.30)}} & 5.20\,{\tiny(0.00)} & 5.48\,{\tiny(0.10)} & 5.82\,{\tiny(0.07)} & \textbf{5.98\,{\tiny(0.06)}} & \textbf{5.98\,{\tiny(0.06)}} \\
L-1B & F16 & 58.35\,{\tiny(0.23)} & 136.39\,{\tiny(0.57)} & 145.68\,{\tiny(1.06)} & \textbf{189.57\,{\tiny(0.38)}} & \textbf{189.57\,{\tiny(0.38)}} & 9.10\,{\tiny(0.01)} & 10.54\,{\tiny(0.01)} & 10.84\,{\tiny(0.06)} & \textbf{10.96\,{\tiny(0.09)}} & \textbf{10.96\,{\tiny(0.09)}} \\
 & Q8 & 54.41\,{\tiny(0.02)} & 243.93\,{\tiny(1.97)} & 245.31\,{\tiny(8.32)} & \textbf{343.09\,{\tiny(2.96)}} & \textbf{343.09\,{\tiny(2.96)}} & 16.36\,{\tiny(0.04)} & 17.01\,{\tiny(0.04)} & 18.61\,{\tiny(0.22)} & \textbf{19.05\,{\tiny(0.25)}} & \textbf{19.05\,{\tiny(0.25)}} \\
L-3B & F16 & 20.27\,{\tiny(0.04)} & 35.96\,{\tiny(1.29)} & 35.83\,{\tiny(0.18)} & 43.45\,{\tiny(0.22)} & \textbf{43.53\,{\tiny(0.50)}} & 3.50\,{\tiny(0.01)} & 3.87\,{\tiny(0.00)} & 3.88\,{\tiny(0.05)} & \textbf{4.02\,{\tiny(0.03)}} & \textbf{4.02\,{\tiny(0.03)}} \\
 & Q8 & 18.68\,{\tiny(0.02)} & 99.36\,{\tiny(0.47)} & 98.72\,{\tiny(0.33)} & \textbf{135.16\,{\tiny(0.48)}} & \textbf{135.16\,{\tiny(0.48)}} & 6.33\,{\tiny(0.01)} & 7.30\,{\tiny(0.02)} & 7.22\,{\tiny(0.03)} & \textbf{7.54\,{\tiny(0.06)}} & \textbf{7.54\,{\tiny(0.06)}} \\
Q-0.5B & F16 & 152.12\,{\tiny(0.11)} & 282.94\,{\tiny(3.51)} & 320.97\,{\tiny(3.57)} & \textbf{399.99\,{\tiny(3.59)}} & \textbf{399.99\,{\tiny(3.59)}} & 21.85\,{\tiny(0.06)} & 18.19\,{\tiny(0.09)} & 22.49\,{\tiny(0.46)} & \textbf{23.71\,{\tiny(0.12)}} & \textbf{23.71\,{\tiny(0.12)}} \\
 & Q8 & 138.96\,{\tiny(0.10)} & 329.03\,{\tiny(2.18)} & 360.97\,{\tiny(3.20)} & \textbf{461.49\,{\tiny(3.41)}} & \textbf{461.49\,{\tiny(3.41)}} & 37.27\,{\tiny(0.12)} & 23.30\,{\tiny(0.13)} & 41.70\,{\tiny(0.19)} & \textbf{41.77\,{\tiny(0.17)}} & \textbf{41.77\,{\tiny(0.17)}} \\
Q-1.5B & F16 & 44.14\,{\tiny(0.01)} & 81.51\,{\tiny(0.32)} & 85.92\,{\tiny(1.03)} & \textbf{96.46\,{\tiny(0.31)}} & \textbf{96.46\,{\tiny(0.31)}} & 7.24\,{\tiny(0.01)} & 7.28\,{\tiny(0.19)} & 7.95\,{\tiny(0.19)} & \textbf{8.04\,{\tiny(0.17)}} & \textbf{8.04\,{\tiny(0.17)}} \\
 & Q8 & 39.76\,{\tiny(0.02)} & 86.12\,{\tiny(0.24)} & 86.13\,{\tiny(0.20)} & \textbf{95.98\,{\tiny(0.65)}} & \textbf{95.98\,{\tiny(0.65)}} & 12.94\,{\tiny(0.02)} & 11.93\,{\tiny(0.28)} & 14.05\,{\tiny(0.42)} & \textbf{14.10\,{\tiny(0.46)}} & \textbf{14.10\,{\tiny(0.46)}} \\
Q-3B & F16 & 21.17\,{\tiny(0.03)} & 42.87\,{\tiny(0.29)} & 41.67\,{\tiny(0.42)} & \textbf{50.97\,{\tiny(0.16)}} & \textbf{50.97\,{\tiny(0.16)}} & 3.66\,{\tiny(0.01)} & 3.79\,{\tiny(0.05)} & 4.08\,{\tiny(0.06)} & \textbf{4.15\,{\tiny(0.06)}} & \textbf{4.15\,{\tiny(0.06)}} \\
 & Q8 & 18.84\,{\tiny(0.02)} & 44.51\,{\tiny(0.24)} & 44.51\,{\tiny(0.11)} & \textbf{50.31\,{\tiny(0.26)}} & \textbf{50.31\,{\tiny(0.26)}} & 6.58\,{\tiny(0.01)} & 6.62\,{\tiny(0.14)} & 7.28\,{\tiny(0.18)} & \textbf{7.46\,{\tiny(0.17)}} & \textbf{7.46\,{\tiny(0.17)}} \\
Q3-0.6B & F16 & 117.97\,{\tiny(0.03)} & 235.97\,{\tiny(2.38)} & 248.32\,{\tiny(1.65)} & \textbf{376.55\,{\tiny(2.71)}} & 375.11\,{\tiny(2.17)} & 17.55\,{\tiny(0.07)} & 14.20\,{\tiny(0.10)} & 18.66\,{\tiny(0.03)} & \textbf{18.71\,{\tiny(0.04)}} & \textbf{18.71\,{\tiny(0.04)}} \\
 & Q8 & 108.81\,{\tiny(0.04)} & 265.99\,{\tiny(1.41)} & 262.24\,{\tiny(1.57)} & \textbf{400.01\,{\tiny(5.27)}} & 399.82\,{\tiny(2.91)} & 29.56\,{\tiny(0.11)} & 18.29\,{\tiny(0.08)} & 31.41\,{\tiny(0.06)} & 31.46\,{\tiny(0.04)} & \textbf{31.49\,{\tiny(0.06)}} \\
Q3-1.7B & F16 & 40.52\,{\tiny(0.05)} & 102.29\,{\tiny(0.49)} & 108.43\,{\tiny(0.86)} & \textbf{169.45\,{\tiny(0.46)}} & 168.91\,{\tiny(0.55)} & 6.50\,{\tiny(0.01)} & 7.22\,{\tiny(0.02)} & 7.32\,{\tiny(0.02)} & 7.40\,{\tiny(0.07)} & \textbf{7.45\,{\tiny(0.02)}} \\
 & Q8 & 36.93\,{\tiny(0.02)} & 162.61\,{\tiny(0.70)} & 158.85\,{\tiny(0.83)} & 242.30\,{\tiny(1.96)} & \textbf{242.95\,{\tiny(1.46)}} & 11.46\,{\tiny(0.09)} & 11.24\,{\tiny(0.04)} & 11.69\,{\tiny(0.18)} & \textbf{12.32\,{\tiny(0.13)}} & 12.29\,{\tiny(0.15)} \\
\bottomrule
\end{tabular}
\end{table*}

\section{Evaluations}
\label{sec:eval}

\subsection{Experimental setup}
We evaluate five operator-dispatch strategies using our extended \llamacpp:
(i)~CPU-only execution (\texttt{CPU}) on the four Cortex-A76 (big) cores;
(ii)~shape-unaware first-come, first-served (\texttt{FCFS}) offloading, which admits MMs in graph order until the NPU memory budget is reached;
(iii)~the dynamic-programming \texttt{knapsack} method of Section~\ref{sec:knapsack};
(iv)~the exact \texttt{ILP} of Section~\ref{sec:ilp}; and
(v)~a CPU--NPU reproduction of HeteroInfer's~\cite{chen2025heteroinfer} weight-partitioning policy (\texttt{HeteroInfer}).
Comparing \texttt{knapsack}/\texttt{ILP} with \texttt{FCFS} isolates the benefit of shape-aware placement, since all use the same NPU backend.

For \texttt{HeteroInfer}, each MM is partitioned along $M$ for concurrent execution on four CPU cores and all three NPU cores.
We profile CPU fractions from 0 to 1 in steps of $1/8$ with 32-row alignment, using three warm-ups and 20 timed runs; after rejecting failures and CPU fallbacks, a brute-force search jointly selects one CPU fraction per geometry to maximize the measured time saving under the NPU-memory budget.
We use CPU--NPU rather than GPU--NPU partitioning because, as shown in Section~\ref{sec:gpu-comparison}, the on-board GPU underperforms the CPU in our measurements and offers more limited inference support.
HeteroInfer's intra-MM partitioning is orthogonal to our inter-MM placement; jointly optimizing both is left for future work.

All strategies use a 3950-MiB NPU memory cap, leaving headroom for driver-side allocations within the 4-GiB device-visible limit.
\texttt{Knapsack} and \texttt{ILP} account for weights and shared activations; \texttt{HeteroInfer}'s brute-force search accounts only for NPU-resident weight partitions, slightly favoring it, while \texttt{FCFS} admits MMs until the cap is reached.

We evaluate nine LLMs from three families: Gemma-3-1B/4B~\cite{gemma3_2025}, Llama-3.2-1B/3B~\cite{llama3_2024}, Qwen2.5-0.5B/1.5B/3B~\cite{qwen2.5}, and Qwen3-0.6B/1.7B~\cite{qwen3}, each in F16 and Q8\_0.
Experiments run on an Orange Pi 5 Pro with Ubuntu 22.04.5 LTS, Linux 6.1.43-rockchip-rk3588, RKNPU driver v0.9.8, and \texttt{librknnrt} v2.3.0.

Stage~1 profiles 154 unique supported geometries. Each geometry is measured on the CPU and under six NPU settings---three core counts $\times$ two activation layouts---using three warm-ups and 20 timed iterations per setting.

For throughput measurements, prefill uses a 100-token prompt and generates two tokens, while decode uses the same prompt and generates 100 tokens.
Reported throughput excludes model loading and warm-up.
We pin four threads to Cortex-A76 cores 4--7, use the \texttt{performance} governor, clear the page cache before each run, start below \SI{50}{\celsius}, and wait \SI{15}{\second} between runs.
Each throughput value averages ten process-isolated runs with shuffled strategy order; the coefficient of variation has a median of 0.54\% and a maximum of 3.6\%.
For each pair of strategies, we compute per-run throughput ratios and report two-sided 95\% Student-$t$ confidence intervals (CIs).

\subsection{Impact on prefill and decode speed}

Table~\ref{tab:p0-throughput} reports mean throughput and standard deviation for all strategies.
\texttt{Knapsack} and \texttt{ILP} select identical deployments in 35 of the 36 model--phase combinations; for 28 of these cells, the same measurements are therefore reported in both columns.

Giving each of the 18 model--quantization pairs equal weight, \texttt{knapsack} improves throughput over \texttt{FCFS} by 32.9\% in prefill and 20.2\% in decode on average, and is faster in every pair in both phases; all 36 95\% CIs for the throughput ratios lie above 1.
Because \texttt{FCFS} uses the same NPU backend and 3950-MiB budget but ignores per-geometry benefits, this comparison isolates the effect of shape-aware placement.
Also, \texttt{FCFS} is slower than \texttt{CPU} in decode for seven pairs.
Against \texttt{CPU}, \texttt{knapsack} improves prefill throughput by 253.8\% on average (102.4--623.6\%) and decode throughput by 12.6\% (6.4--20.4\%).

\texttt{HeteroInfer} provides a stronger heterogeneous baseline through concurrent CPU--NPU execution.
Nevertheless, \texttt{ILP} improves over \texttt{HeteroInfer} by 29.8\% in prefill and 2.2\% in decode on average (7.1--55.8\% and 0.2--5.4\% across pairs), and is faster in all 18 pairs in both phases.
The 95\% CIs favor \texttt{ILP} in all 18 prefill and 14 decode pairs, and \texttt{knapsack} in all 18 prefill and 13 decode pairs; none favor \texttt{HeteroInfer}.
\texttt{Knapsack} achieves nearly identical gains of 29.8\% and 2.2\%, respectively.
\texttt{HeteroInfer}'s brute-force search selects NPU-only execution for 89\% of offloaded geometries; CPU--NPU splits occur in only 8 of the 36 deployment plans, all for F16.
Thus, its selected deployments largely reduce to NPU-only placement rather than heterogeneous partitioning.
The smaller decode gap is consistent with memory-bandwidth-bound decoding once weights reside on the NPU.

\begin{figure}[t]
    \centering
    \includegraphics[width=0.95\linewidth]{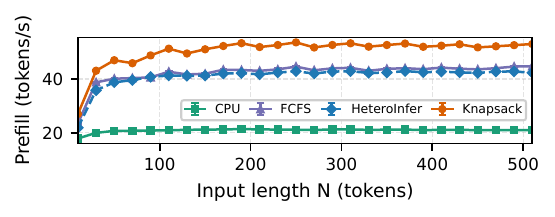}
    \caption{Prefill throughput (tokens/s) on Qwen2.5-3B F16 across prompt lengths from 10 to 510 tokens. Points show the mean of three runs; error bars show the standard deviation.}
    \label{fig:prefill_vs_prompt_size}
\end{figure}

\subsection{Varying prompt size}
Figure~\ref{fig:prefill_vs_prompt_size} varies the Qwen2.5-3B F16 prompt from 10 to 510 tokens in steps of 20 under \texttt{CPU}, \texttt{FCFS}, \texttt{HeteroInfer}, and \texttt{knapsack}, with \texttt{HeteroInfer} and \texttt{knapsack} using plans optimized for the 100-token prompt in Table~\ref{tab:p0-throughput}; each value is the mean of three runs.
\texttt{CPU} remains near 21~tokens/s beyond 50 tokens, while \texttt{FCFS} levels off at 40--45~tokens/s.
Under \texttt{knapsack}, prefill throughput rises from 27.0~tokens/s at 10 tokens to 47.0~tokens/s at 50 tokens, plateaus beyond about 100 tokens, and peaks at 53.7~tokens/s at 250 tokens; at 510 tokens, it remains within 1.1\% of the peak.
Across the measured range, \texttt{knapsack} is $1.5\times$--$2.5\times$ faster than \texttt{CPU} (geometric mean $2.4\times$), $1.11\times$--$1.23\times$ faster than \texttt{FCFS} ($1.19\times$), and $1.16\times$--$1.26\times$ faster than \texttt{HeteroInfer} ($1.23\times$).
It is the fastest of all four methods at each of the 26 prompt lengths, showing that a plan optimized for one representative prompt length remains effective across the entire measured range.

\begin{figure}[t]
    \centering
    \includegraphics[width=0.95\linewidth]{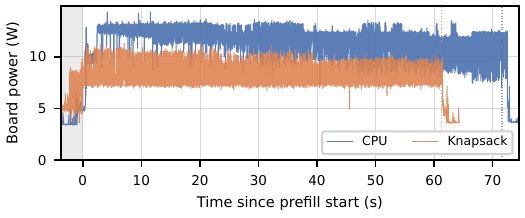}
    \caption{Representative board-level power traces for \texttt{CPU} and \texttt{knapsack} on Llama-3.2-1B Q8\_0 with a 100-token prompt and 1000-token output. $t=0$ marks the start of prefill; the colored dotted lines mark the end of decode for each strategy.}
    \label{fig:power_trace}
\end{figure}

\subsection{Power and energy consumption}
We measure board-level power over an end-to-end Llama-3.2-1B Q8\_0 session with a 100-token prompt and 1000-token output, comparing \texttt{CPU} with \texttt{knapsack} using the Table~\ref{tab:p0-throughput} deployment plans for prefill and decode.
Power is sampled at 100~Hz using an external FNIRSI FNB58 USB meter inline with the board supply and recorded on a separate host.
Phase boundaries are obtained from the inference log, with host and board clocks aligned using a measured offset.
Each configuration is run three times, alternating \texttt{CPU} and \texttt{knapsack} sessions, with the SoC below \SI{50}{\celsius} at the start of each run.

Figure~\ref{fig:power_trace} shows one board-level power trace each for \texttt{CPU} and \texttt{knapsack}.
\texttt{Knapsack} reduces average decode power from 11.9 to 8.4~W (29\%) and energy per generated token from 0.83 to 0.51~J (38\%).
Prefill energy drops by 85\% (15.9 to 2.4~J), as the NPU processes the 100-token prompt in 0.28~s.
The SoC reaches \SI{64}{\celsius} using \texttt{knapsack} by the end of the session, compared with \SI{80}{\celsius} under \texttt{CPU}.
Across the three runs, energy per token varies by less than 1\% of its mean during decode, while prefill energy varies by less than 5\%.

\subsection{Comparison with GPU-based inference}\label{sec:gpu-comparison}
To contextualize our results, we run the same GGUF models on the board's Mali-G610 GPU using \llamacpp's CLBlast-based OpenCL backend, whose last Mali-capable version (June 2024) cannot load Gemma-3 or Qwen3.
Its outputs match the CPU path within 0.1\% in WikiText-2 perplexity.
Across the ten Llama-3.2 and Qwen2.5 variants, the GPU achieves only 0.40--0.54$\times$ CPU prefill throughput and 0.20--0.48$\times$ CPU decode throughput.
Consequently, \texttt{knapsack} is 4.5--15.1$\times$ faster in prefill and 2.4--5.7$\times$ faster in decode than this GPU backend.

We also evaluate \emph{MLC-LLM}~\cite{mlc-llm}, using Apache TVM~\cite{chen2018tvm} OpenCL kernels with w4a16 quantization.
On the five models it could convert, \texttt{knapsack} at w8a32 is 11--34$\times$ faster in prefill and 3.6--5.8$\times$ faster in decode.
Because the engines differ in software stack and quantization, these results provide contextual rather than normalized engine-to-engine comparisons, but show that the RKNPU backend is the fastest evaluated accelerator path on this SoC.

\subsection{Practical Considerations}
\label{sec:practical}

\para{Optimization overhead.}
\label{sec:solver-runtime}
We compare the \texttt{ILP} (COIN-OR Branch and Cut solver~\cite{coinor}) with our \texttt{knapsack} solution on the Orange Pi 5 Pro across nine models, both F16 and Q8\_0, and prompt lengths of 10--510 tokens.
\texttt{Knapsack} reduces runtime by 6--48\%, with larger gains for smaller models.
Solver runtime varies little with prompt length because the number of geometry classes~$\kappa$ is fixed per model; only profiled benefits and activation-memory costs change.
Stage~2 runtime is negligible relative to inference, allowing optimization at model initialization, although all reported results use offline-computed plans.
\texttt{Knapsack} avoids the external ILP-solver dependency while achieving nearly identical throughput (Table~\ref{tab:p0-throughput}).

\para{Warm-up overhead.}
NPU placement adds one-time weight layout transformation, Q8\_0 requantization, and buffer allocation.
Excluding model loading, warm-up takes 1.9 versus 0.1~s for Llama-3.2-1B Q8\_0 and 8.6 versus 0.7~s for Gemma-3-4B F16; the latter is the largest increase among the 18 pairs.
With 100-token prompts and outputs per interaction, cumulative \texttt{llama-server} latency falls below the CPU baseline from the third interaction onward.
We do not optimize warm-up; caching weights in the native NPU layout on disk could remove the dominant transformation cost.

\para{Accuracy.}
To evaluate the Q8\_0 CPU--NPU path, we measure WikiText-2 \cite{WikiText} perplexity using 128 non-overlapping 512-token chunks with a batch size of 100 tokens, matching the prefill geometry of Table~\ref{tab:p0-throughput}.
The paths differ in quantization granularity: GGML's Q8\_0 kernels use one scale per 32-element block for both operands, whereas RKNN's INT8 MM uses per-row weight scales and a per-tensor activation scale.
Across the nine Q8\_0 models, NPU offloading incurs a modest PPL increase of 0.07--0.45 (0.7--2.0\%) over CPU-only inference, with a mean increase of 1.33\%.
This stems from RKNN's coarser quantization rather than the placement policy; prior methods suggest that fine-tuning under the target quantization scheme can reduce this degradation~\cite{liu2024llmqat,chen2025efficientqat}.

\section{Related Work}
\label{sec:related}

\para{LLM inference on edge devices.}
Tight memory and compute budgets motivate compression techniques such as quantization and structural pruning~\cite{frantar2022gptq,lin2024awq}, and specialized runtimes such as MLC-LLM~\cite{mlc-llm} and MNN~\cite{wang2024mnn} that replace general-purpose frameworks with device-specific stacks.
We extend \llamacpp with a modular NPU backend supporting F16 and Q8\_0 execution, preserving its portability and ecosystem, while our MM placement framework remains orthogonal to model compression.
Closed-source vendor engines~\cite{rkllm,qualcomm_qenie_2024} target specific platforms but expose limited configurability. RKLLM~\cite{rkllm}, for example, supports only W8A8 and lacks features such as continuous batching.

\para{Heterogeneous offloading and operator-level configuration.}
Prior systems exploit heterogeneous hardware at different granularities: HeteroInfer~\cite{chen2025heteroinfer} partitions tensors across processors, \texttt{llm.npu}~\cite{xu2025llmnpu} targets NPU execution, and PowerInfer-2~\cite{xue2024powerinfer2} decomposes computation based on activation sparsity.
In contrast, our method jointly considers per-MM backend choice and NPU configuration as a function of geometry while enforcing a bounded accelerator-memory budget.
Learning-based schedulers make deployment decisions online~\cite{blanco2024relmas,kanani2025thermos,dvfo2024}, incurring per-decision inference overhead; our framework profiles MM geometries offline, optimizes placement once, and reduces runtime dispatch to constant-time lookup.

\section{Conclusion}
\label{sec:concl}

This paper presented a two-stage framework for shape-aware MM placement on heterogeneous edge SoCs with bounded NPU address spaces.
Geometry-level profiling and memory-aware selection are realized in a Rockchip NPU backend for \llamacpp with per-MM backend, core-count, and activation-layout control.
Across the evaluated models, shape-aware placement consistently outperforms shape-unaware FCFS and our reproduction of the state-of-the-art HeteroInfer baseline in both prefill and decode.
Future work includes piecewise policies for wider prompt-length ranges and MM partitioning along $K$ and $N$ in addition to $M$.

\para{Generalizability.}
The properties our framework builds on are common across edge NPU platforms.
Qualcomm Hexagon~\cite{codrescu2014hexagon,qualcomm_qenie_2024}, MediaTek APU~\cite{dimensity}, Arm Zhouyi~\cite{zhouyi_npu_architecture}, and Huawei Ascend~\cite{ascend_cann} operate under accelerator-specific memory constraints and expose configurable execution through vendor runtimes, making shape-dependent CPU--NPU performance relevant beyond RKNN.
We have also validated the framework on multiple RK3588/RK3588s boards, including Orange Pi 5 Pro, 5 Plus, and 5 Ultra, confirming portability across devices using the same RKNN stack.
Porting to other NPU stacks requires a backend exposing comparable per-operator controls, re-running Stage~1, and adapting Stage~2's resource model to platform-specific constraints; the underlying optimization framework remains unchanged.
Validation on a non-RKNN NPU platform is left for future work.

\balance
\bibliographystyle{ieeetr}
\bibliography{sample-base}

\end{document}